%% file: main.tex
\documentclass[11pt]{article}

\usepackage[T1]{fontenc}
\usepackage[utf8]{inputenc}
\usepackage{lmodern}
\usepackage[margin=2.5cm]{geometry}
\usepackage{amsmath,amssymb,amsthm}
\usepackage{graphicx}
\usepackage{booktabs}
\usepackage{microtype}
\usepackage{fancyvrb}
\usepackage{upquote}
\usepackage{orcidlink}
\usepackage[round,authoryear]{natbib}
\newtheorem{proposition}{Proposition}
\theoremstyle{definition}
\newtheorem{definition}{Definition}

\DeclareMathOperator{\Var}{Var}
\DeclareMathOperator{\Cor}{Cor}
\DeclareMathOperator{\RE}{RE}

\input{numbers.tex}

\title{Reconstruction error in population-adjusted indirect comparisons\\[0.5em]
\large A research note}
\author{Jonas Esser\orcidlink{0009-0005-4964-5525}\thanks{Corresponding author.
Email: \href{mailto:jonas.esser@boehringer-ingelheim.com}{\texttt{jonas.esser@boehringer-ingelheim.com}}},
Daniel Saure\orcidlink{0009-0009-0049-7196}\\[0.3em]
\normalsize Boehringer Ingelheim Pharma GmbH \& Co.\ KG,
Ingelheim am Rhein, Germany}

\begin{document}

\maketitle

\begin{abstract}
In population-adjusted indirect comparisons (PAICs),
we wish to estimate what the treatment effect of interest
in one clinical trial would be in the population of
another trial, for which we typically have only aggregate
data rather than individual patient data (IPD).
In doing so, we often need to make assumptions about
the joint distribution of the baseline covariates in
this trial.
When the conditional treatment effect is not affine
in the functions defining the published moments of
the covariates, such as means and second moments,
these moments may not suffice to identify the treatment
effect of interest.
We refer to the error incurred by averaging over an
incorrect covariate distribution as
\emph{reconstruction error}, and show how it can be
separated from the error incurred in estimating the
outcome model.
We give a characterisation of the conditional treatment
effects for which matching the published moments
suffices to rule out reconstruction error.
We further construct a toy example in which three
reconstructions based on commonly used approaches
yield treatment effect estimates of the wrong sign,
despite the outcome model being correctly specified
and the means, standard deviations and correlations
of the covariates being approximately correct.
In one of these reconstructions, even the marginal
distributions of the covariates are known exactly.
We discuss the implications of these findings for
the practical use of PAICs, with particular emphasis
on the difficulties that may arise when using flexible
non-linear outcome models.
\end{abstract}

\section{Introduction}

Health technology assessment (HTA) frequently requires a comparison
of a sponsor's treatment $B$ with a competitor's treatment $C$ when
no head-to-head trial exists. In the anchored setting, there are two
trials comparing $B$ and $C$, respectively, against a common
comparator $A$: the sponsor has individual patient data (IPD) from
the $AB$ trial, while the $AC$ trial is available only through
published aggregate data. The relative effect of $B$ versus $C$ can
then in principle be estimated through an indirect comparison.
The standard indirect comparison \citep{bucher1997}
requires, in particular, that the relative effect of
$B$ versus $A$ is the same in both trial populations
on the effect scale of interest. Population-adjusted indirect comparisons relax this
assumption by adjusting for differences in effect modifiers between
the trials \citep{phillippo2016tsd18, phillippo2018mdm}.

PAICs rely on information about the distribution of covariates
in the $AC$ trial, which is usually available only in aggregate.
Outcome-regression methods, such as simulated treatment comparison
(STC), G-computation and multilevel network meta-regression (ML-NMR),
average a fitted model over a covariate distribution that is
reconstructed from published summary statistics, typically
using assumed marginal distributions combined with
independence or a Gaussian copula whose correlation
parameters are informed by the IPD
\citep{phillippo2020mlnmr, remiro2022}.
Matching-adjusted indirect comparison (MAIC) instead reweights
the IPD to match the published means, and sometimes variances
\citep{signorovitch2010}.

Trial publications typically report summary statistics of the
baseline covariates, such as means, standard deviations, proportions
and quantiles. These can, under appropriate conditions, be expressed
in terms of moments, i.e.\ expectations of known functions of the
covariates (Section~\ref{sec:theory}), and we refer to them as
\emph{published moments}. They generally do not identify the joint
covariate distribution: many distributions share the same published
moments. This is widely acknowledged in principle, and simulation
evidence suggests that for linear or generalised linear outcome
models, the consequences can be modest \citep{phillippo2020sim}.
In our experience, however, relatively little attention is paid to the assumptions made in reconstructing the joint distribution, compared to the attention paid to the specification of the outcome model.

We refer to the error that arises from averaging over a
reconstructed, rather than the true, $AC$ covariate distribution
as \emph{reconstruction error} (Definition~\ref{def:re}).
It is distinct from the more familiar bias due to misspecification
of the outcome model, and can be present even when the latter is known exactly. The question we address in this note is under what circumstances the published moments suffice to estimate the treatment effect of interest without incurring reconstruction error. We give a simple mathematical characterisation in Section~\ref{sec:theory}, and show through a toy example in Section~\ref{sec:toy} that the error can, in principle, be arbitrarily large.

\section{Some theory}\label{sec:theory}

Let $S\in\{AB,AC\}$ denote trial
membership and $X$ the vector of baseline covariates.
We further define the conditional treatment effect
of $B$ versus $A$ in the $AB$ trial by
\[
    \tau(x):=E[Y^B-Y^A\mid X=x,S=AB].
\]
Under the usual conditional constancy assumption,
this is also the conditional treatment effect in
the $AC$ trial.
For the indirect comparison, we are interested in
the average of $\tau(x)$ over the $AC$ population,
i.e.,
\[
    \Delta_{BA}^{AC}
    :=\int\tau(x)\,P_{AC}(\mathrm{d}x),
\]
where $P_{AC}$ denotes the distribution of $X$ in
the $AC$ trial. We assume throughout that the relevant expectations exist and that the conditional effect is identified on
the covariate support of interest.

We work on the additive scale throughout this paper, for simplicity. For other measures of treatment effect, such as the marginal odds ratio, the quantity of interest is generally not obtained by merely averaging the conditional treatment effect over $P_{AC}$, although similar difficulties arise as a result of not knowing $P_{AC}$.

Suppose that the published moments are
$\gamma = E_{AC}[g(X)]$ for a known vector of functions
$g = (g_1, \dots, g_K)$. Means correspond to $g_k(x) = x_j$,
standard deviations to the pair $x_j, x_j^2$, proportions of
binary covariates to indicators, and correlations, together
with the marginal means and variances, to products $x_j x_l$.
For continuous distributions with strictly increasing
distribution functions, a reported quantile $q$ of $x_j$
can similarly be expressed through the indicator
$\mathbf{1}\{x_j \le q\}$.
Let $\mathcal{P}(\gamma)$ be the set of all covariate
distributions with these moments.

In practice, we do not know $P_{AC}$ and instead work with some other distribution $Q$, which may be obtained by simulating patients (as in some implementations of STC and ML-NMR) or by reweighting the patients in the $AB$ trial (as in MAIC).

\begin{definition}[reconstruction error]\label{def:re}
For a conditional effect function $\phi$ and a reconstruction
$Q$ of the $AC$ covariate distribution, the
\emph{reconstruction error} is
\[
\RE(\phi, Q) =
\int \phi\, \mathrm{d}Q -
\int \phi\, \mathrm{d}P_{AC}.
\]
\end{definition}

In outcome-regression methods such as STC, where we estimate
the true conditional effect $\tau$ through some $\hat\tau$,
the error of the transported estimate decomposes as
\[
\int \hat\tau\, \mathrm{d}Q - \Delta_{BA}^{AC}
=
\underbrace{
\int (\hat\tau - \tau)\, \mathrm{d}P_{AC}
}_{\text{outcome-model error}}
+
\underbrace{
\RE(\hat\tau, Q)
}_{\text{reconstruction error}}.
\]

MAIC fits no outcome model, but an analogous decomposition
holds. Let $\hat w_1, \dots, \hat w_n$ be the MAIC weights
of the $AB$ patients, normalised to sum to one, and let
$Q = \sum_i \hat w_i\, \delta_{x_i}$ be the reweighted
$AB$ sample, which reproduces the specified moments by
construction when the balancing problem is feasible. Then
\[
\hat\Delta_{BA}^{\mathrm{MAIC}} - \Delta_{BA}^{AC}
=
\underbrace{
\Bigl(\hat\Delta_{BA}^{\mathrm{MAIC}}
- \int \tau\, \mathrm{d} Q\Bigr)
}_{\text{estimation error}}
+
\underbrace{
\RE(\tau, Q)
}_{\text{reconstruction error}},
\]
where
$\int \tau\, \mathrm{d} Q
= \sum_i \hat w_i\, \tau(x_i)$
sums over the patients in both arms.
The first term reflects the fact that each patient's outcome
is observed under only one treatment, including outcome noise
and chance covariate imbalance between the treatment arms.
The second term is the reconstruction error evaluated at the
\emph{true} $\tau$ (note the difference to the STC setting,
where we evaluate the recontruction error at the estimated $\hat\tau$).

We now want to establish under what conditions
$\RE(\phi,Q)=0$ is ensured by matching the published moments. We do this in form of a mathematical proposition with a complete proof. The details of the proof are not really necessary to understand the point of the paper, and readers are invited to skip the proof if they wish to do so.

\begin{proposition}\label{prop:identification}
Let $\mathcal{X}$ be the covariate space and let
$\phi,g_1,\ldots,g_K:\mathcal{X}\to\mathbb{R}$ be measurable
functions. Assume that all expectations under consideration exist.
The following statements are equivalent:
\begin{enumerate}
    \item $\phi$ is affine in the moment functions $g$, i.e.,
    there exist $a\in\mathbb{R}$ and $b\in\mathbb{R}^K$ such that
    \[
        \phi(x)=a+b^\top g(x)
        \qquad\text{for all }x\in\mathcal{X}.
    \]
    \item For every admissible moment vector $\gamma$,
    the integral $\int\phi\,\mathrm{d}P$ is constant over
    $\mathcal{P}(\gamma)$.
\end{enumerate}
If these conditions hold, then
\[
    \int\phi\,\mathrm{d}P=a+b^\top\gamma
    \qquad\text{for every }P\in\mathcal{P}(\gamma).
\]
Hence, $\RE(\phi,Q)=0$ for every reconstruction
$Q\in\mathcal{P}(\gamma)$; in particular, if $\tau$ is of this
form, $\Delta_{BA}^{AC}$ is identified by the published moments.
\end{proposition}

\begin{proof}
The implication (1) $\Rightarrow$ (2) follows immediately
from linearity of the integral.

For the converse, suppose that $\phi$ is not affine in $g$.
For each $x\in\mathcal X$, define
\[
    v(x):=(1,g_1(x),\ldots,g_K(x),\phi(x))^\top
    \in\mathbb R^{K+2},
\]
and let
\[
    V:=\operatorname{span}\{v(x):x\in\mathcal X\}.
\]
We claim that the last standard basis vector $e_{K+2}$
of $\mathbb R^{K+2}$ is contained in $V$.
To see this, suppose that $e_{K+2}\notin V$.
Since $(V^\perp)^\perp=V$, there must then exist a vector
$u=(u_0,\ldots,u_{K+1})^\top\in V^\perp$ such that
\[
    u^\top e_{K+2}=u_{K+1}\neq 0.
\]
Since $v(x)\in V$ for all $x\in\mathcal X$, we have
\[
    u^\top v(x)
    =u_0+\sum_{k=1}^K u_kg_k(x)+u_{K+1}\phi(x)
    =0.
\]
Rearranging, we obtain
\[
    \phi(x)
    =-\frac{u_0}{u_{K+1}}
    -\sum_{k=1}^K\frac{u_k}{u_{K+1}}g_k(x)
    \qquad\text{for all }x\in\mathcal X,
\]
which contradicts our assumption that $\phi$ is not
affine in $g$.

Hence, $e_{K+2}\in V$, and by the definition of $V$
there exist finitely many points
$x_1,\ldots,x_m\in\mathcal X$ and coefficients
$c_1,\ldots,c_m\in\mathbb R$ such that
\[
    \sum_{i=1}^m c_iv(x_i)=e_{K+2}.
\]
Equivalently,
\[
    \sum_{i=1}^m c_i=0,\qquad
    \sum_{i=1}^m c_i g(x_i)=0,\qquad
    \sum_{i=1}^m c_i\phi(x_i)=1.
\]

Writing $c_i=c_i^+-c_i^-$, where
$c_i^+=\max\{c_i,0\}$ and $c_i^-=\max\{-c_i,0\}$,
we have
\[
    s:=\sum_{i=1}^m c_i^+
      =\sum_{i=1}^m c_i^->0.
\]
Define two probability measures by
\[
    P=\frac{1}{s}\sum_{i=1}^m c_i^+\delta_{x_i},
    \qquad
    Q=\frac{1}{s}\sum_{i=1}^m c_i^-\delta_{x_i}.
\]
By construction,
$    \int g\,\mathrm{d}P
    =\int g\,\mathrm{d}Q,$
so that $P,Q\in\mathcal P(\gamma)$ for some $\gamma$.
However,
\[
    \int\phi\,\mathrm{d}P-\int\phi\,\mathrm{d}Q
    =\frac{1}{s}\sum_{i=1}^m c_i\phi(x_i)
    =\frac{1}{s}\neq 0.
\]
This contradicts (2) and completes the proof.
\end{proof}

Here $\phi$ is the true $\tau$ in the MAIC setting and the
estimated $\hat{\tau}$ in the STC setting.
Proposition~\ref{prop:identification}
thus characterises the conditional effect functions for which
matching the published moments guarantees the absence of
reconstruction error, irrespective of the underlying covariate
distribution. Note that the converse is a statement across all
admissible moment vectors $\gamma$: if $\phi$ is not affine
in $g$, identification may still hold for particular values
of $\gamma$, but it is no longer guaranteed in general.
Section~\ref{sec:toy} gives an explicit example in which
identification fails.

\section{A toy example}\label{sec:toy}

We now construct a toy example to illustrate how large a reconstruction error can be incurred, even if we estimate the conditional treatment effect well and the chosen reconstruction $Q$ correctly match the means, variances and correlations in the true $P_{AC}.$

\subsection{Setup}
In the $AB$ trial, $x_1, x_2 \sim N(0,1)$ independently,
with treatment assignment probability $1/2$ and
$n_{AB} = \nAB$. The outcome is
\[
Y = x_1 + x_2 + Z\,\tau(x) + \varepsilon,
\qquad
\tau(x) = -0.7 + x_1^2 x_2,
\qquad
\varepsilon \sim N(0,1),
\]
Here, $Z=1$ indicates that the patient receives treatment
$B$, and $Z=0$ that the patient receives treatment $A$.
The error term $\varepsilon$ is independent of the
covariates and the treatment assignment. Higher outcome values are assumed
to be preferable.
The same model is fitted to the $AB$ IPD, so the outcome
model is correctly specified.

In the $AC$ population, let $x_1,\eta \sim N(0,1)$
independently and define
\[
x_2 = \frac{x_1^2-1}{2}+\frac{\eta}{\sqrt{2}}.
\]
Then
\[
E(x_2)=0,\qquad
\Var(x_2)=1,\qquad
\Cor(x_1,x_2)=0.
\]
By design, there is some considerable dependence
between $x_1$ and $x_2$, even though the two covariates
are uncorrelated. Half of the variance of $x_2$ is
explained by its conditional mean given $x_1$, and
the other half is due to independent Gaussian noise.

\subsection{True transported effect}
Since
\[
E_{AC}(x_1^2 x_2)
=
\frac{E(x_1^4)-E(x_1^2)}{2}
+
\frac{E(x_1^2\eta)}{\sqrt{2}}
=
\frac{3-1}{2} + 0
=
1,
\]
the true effect is $\Delta_{BA}^{AC}=-0.7+1=0.3$,
such that treatment $B$ is better than $A$ in the
$AC$ population.

\subsection{Reconstructions}
We compare three reconstructions of the $AC$ population.
The first and third rely on information typically available
in practice, while the second additionally assumes knowledge
of the exact target marginal distributions and correlation.

\begin{enumerate}

\item \emph{Bivariate normal}:
normal marginals with the published $AC$ means and standard
deviations, and the correlation estimated from the $AB$ IPD.

\item \emph{Exact marginals}:
the exact $AC$ marginal distributions,
\[
x_1\sim N(0,1),
\qquad
x_2\overset{d}{=}
\frac{U-1}{2}+\frac{V}{\sqrt{2}},
\]
where $U\sim\chi_1^2$ and $V\sim N(0,1)$ are independent,
combined with the correct population correlation of zero.
We can easily simulate from these marginal
distributions by drawing $x_1$, $U$ and $V$
independently, which is equivalent to using a
Gaussian copula with correlation parameter zero.
Note that we give ourselves much more information
about the $AC$ population here than would usually
be available in practice.

\item \emph{MAIC reweighting}:
entropy-balancing weights on the $AB$ IPD matching the
published $AC$ means and standard deviations.

\end{enumerate}

\begin{table}[ht]
\centering
\caption{Covariate summaries of the true $AC$ population
and of the three reconstructions.}\label{tbl:summaries}
\begin{tabular}{lrrrrr}
\toprule
 & Mean $x_1$ & Mean $x_2$ & SD $x_1$ & SD $x_2$ & Cor \\
\midrule
\SummaryRows
\bottomrule
\end{tabular}
\end{table}

\begin{figure}[ht]
\centering
\includegraphics[width=0.85\textwidth]{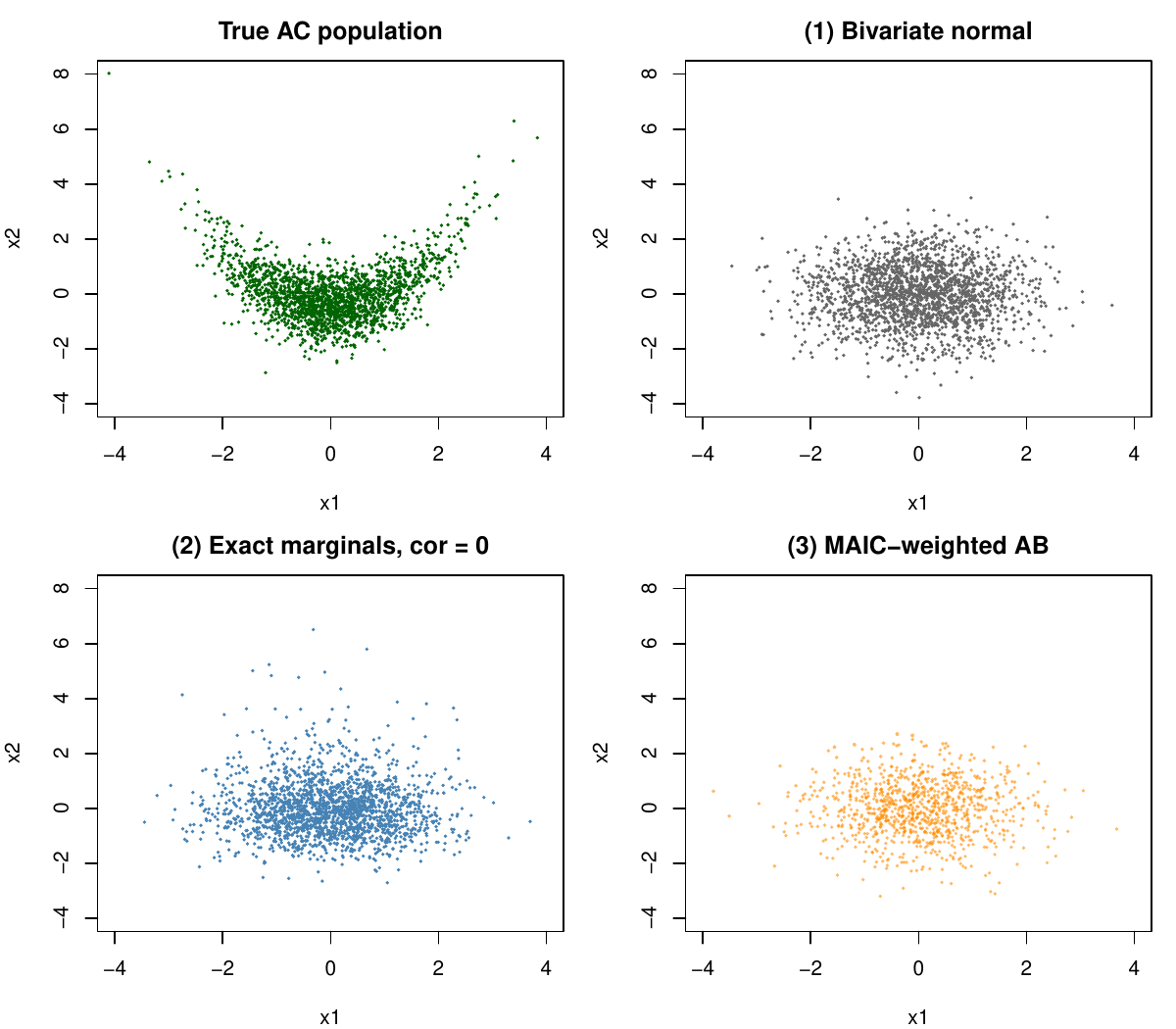}
\caption{The true $AC$ population and the three reconstructions.
All have approximately the same means, standard deviations
and correlation, but differ in their non-linear dependence
structure. In panel (3), point area is proportional to
the MAIC weight.}\label{fig:populations}
\end{figure}

\subsection{Results}
In Table~\ref{tbl:summaries}, we see that the
reconstructions are all quite satisfactory in terms
of the means, standard deviations and correlations.
However, comparing the scatterplots in
Figure~\ref{fig:populations}, we see that the
joint distributions are rather different.
Table~\ref{tbl:results} reports the transported effects.

\begin{table}[ht]
\centering
\caption{Transported effect of $B$ versus $A$ in the
$AC$ population.}\label{tbl:results}
\begin{tabular}{lr}
\toprule
Method & Effect \\
\midrule
Analytical true effect & $0.30$ \\
True effect in simulated $AC$ population & $\resTruth$ \\
STC using the true $AC$ IPD & $\resTrueIPD$ \\
STC, (1) bivariate normal & $\resNormal$ \\
STC, (2) exact marginals, correct correlation & $\resExact$ \\
MAIC, (3) & $\resMAICout$ \\
\bottomrule
\end{tabular}
\end{table}

From Table~\ref{tbl:results}, we see that the outcome
model gives an estimate of $\resTrueIPD$ for the
average treatment effect when evaluated for the true
$AC$ covariates, compared to the true value of
$\resTruth$ for this sample.
The difference between the two is precisely the
outcome-model error in the decomposition given in
Section~\ref{sec:theory}.
All three reconstructions lead us to conclude that
$B$ is inferior to $A$ in the $AC$ population, although
the true treatment effect is positive.

To get some intuition for why these results arise, let us consider the three reconstructions at the population level.
Under any bivariate normal distribution with zero means,
$E(x_1^2 x_2)$ is an odd moment and vanishes.
Under independence, it equals
$E(x_1^2)\,E(x_2)$, which again vanishes since
$E(x_2)=0$, regardless of the precise form of the
marginal distributions.
As for MAIC, recall that we only match the means
and variances of $x_1$ and $x_2$ separately.
The population-level weighting function therefore
factorises as $w_1(x_1)w_2(x_2)$, which means that
the weighted population retains the independence
of $x_1$ and $x_2$.

Consequently, for each of the three population-level
reconstructions $Q$, we obtain
\[
\int \tau\,\mathrm{d}Q=-0.7,
\]
and hence
\[
\RE(\tau,Q)=-0.7-0.3=-1.
\]
Thus, even if we knew $\tau$ exactly and had no sampling
error, we would still conclude that $B$ is worse than
$A$ in the $AC$ population.

None of these reconstructions captures the non-linear
dependence present in the $AC$ population, and nothing
in the published moments indicates that it should.
In particular, the second reconstruction demonstrates
that even knowing the exact marginal distributions
and the correct correlation does not suffice
to identify the transported effect.

\subsection{Arbitrarily large reconstruction error}

It is easy to see from the preceding example that
the reconstruction error can be arbitrarily large.
Suppose that we instead define the conditional
treatment effect as
\[
    \tau_\lambda(x_1,x_2)
    :=-0.7+\lambda x_1^2x_2,
\]
for some $\lambda\in\mathbb{R}$.
Then
\[
    \int\tau_\lambda\,\mathrm{d}P_{AC}
    =-0.7+\lambda,
\]
while for any reconstruction $Q$ under which
$x_1$ and $x_2$ are independent and which reproduces
the published marginal moments, we have
\[
    \int\tau_\lambda\,\mathrm{d}Q=-0.7.
\]
Thus, $\RE(\tau_\lambda,Q)=-\lambda$, and we can
make the reconstruction error arbitrarily large
in absolute value by choosing $\lambda$ accordingly.

\section{Discussion}

Our example in Section~\ref{sec:toy} is of course
somewhat artificial, both in terms of how the treatment
effect depends on the covariates and in terms of the
joint distribution we assume for the covariates in the
$AC$ trial.
We do not claim that such large reconstruction errors
are common in practice.
Rather, we wish to draw attention to the fact that
even if we estimate the conditional treatment effect
very well, and have surprisingly detailed information
about the marginal distributions and correlations of
the covariates in the $AC$ trial, we may still estimate
the treatment effect of interest rather poorly.

Whether or not this is a problem in a given application
depends to a large extent on the way in which the
conditional treatment effect depends on the covariates.
For example, if $\tau(x)$ is affine in $x$, the means
of the covariates suffice to identify its average over
the $AC$ population, and there is nothing to be gained
in this regard by making further refinements to the
reconstructed population.
If we additionally include terms of the form
$c_{jl}x_jx_l$ in the conditional treatment effect,
matching the corresponding cross-moments suffices
to account for these terms.
Given the correct means and variances, this amounts
to getting the correlations right.
How much of an error we incur by misspecifying the
correlations will then depend on the coefficients
associated with such products in the conditional
treatment effect.

The situation is somewhat more complicated when we
use generalised linear models.
For example, if we model a binary outcome using a
logistic regression model, the conditional treatment
effect on the risk-difference scale will generally
be a non-linear function of the covariates.
We can thus no longer take it for granted that matching
the means of the covariates, or indeed also their
variances and correlations, suffices.
That being said, the simulation experiments of
\citet{phillippo2020sim} suggest that the problem
may not be particularly severe in some such settings.

We are particularly interested in what this means
for the use of more flexible outcome models in PAICs.
In the causal inference literature, non-parametric
models such as Bayesian additive regression trees
are often advocated as a means of avoiding bias due
to strong parametric assumptions
\citep{hahn2020bayesian}.
Naturally, one might also want to use such models
in STCs, for similar reasons.
However, given the flexibility of these models, there
is little reason to expect that the estimated conditional
treatment effect will be affine in the functions $g$
whose expectations are available to us.
In using a more flexible outcome model, we may thus
be able to estimate $\tau$ much better, without
necessarily being able to estimate its average over
the $AC$ population any better.

There are several points which we think are worth
bearing in mind when conducting PAICs in light of
these considerations.

Firstly, we think it is important to recognise that
the way in which the $AC$ population is reconstructed
constitutes a modelling assumption in its own right.
For example, when using a Gaussian copula with
correlations taken from the $AB$ IPD, we are making
rather strong assumptions about the joint
distribution in the $AC$ trial, which we cannot
usually verify from the available data.
We would therefore like to see these assumptions
discussed more explicitly in applications of PAICs.

Secondly, it would seem reasonable to investigate
how sensitive the estimated treatment effect is to
these assumptions.
For example, we could repeat the analysis using
different copulas, different values for the
correlations, or by reweighting the $AB$ IPD rather
than simulating a new population.
However, we stress that agreement between the
estimates obtained in this manner does not imply
that the reconstruction error is small.
Indeed, in our toy example, all three approaches
to reconstruction fail to account for the same
aspect of the joint distribution.

Finally, it is worth considering the form of the
estimated conditional treatment effect itself.
Recall from Proposition~\ref{prop:identification}
that there is no reconstruction error if
$\hat\tau$ is affine in the functions $g$ whose
expectations we match.
If $\hat\tau$ is reasonably well approximated by
such a function over the relevant covariate space,
there may be little reason for concern.
Conversely, if the non-linear component of
$\hat\tau$ is substantial, it would seem worthwhile
to investigate how much the treatment effect
estimate depends on the assumptions we make about
the $AC$ population.

In particular, we would be interested in seeing to
what extent the advantages of flexible outcome
models demonstrated in other causal inference
settings carry over to PAICs, given the additional
difficulty that we do not know the covariate
distribution of the population of interest.

\section*{Use of AI tools}

AI-based tools (Microsoft Copilot, Claude Opus 5.5, GPT‑6.2 Astra) were
used to assist with drafting the text and the accompanying
code. The authors have carefully checked all content,
including the mathematical arguments, code and results,
and take full responsibility for the manuscript.

\bibliographystyle{plainnat}
\bibliography{references}

\clearpage
\appendix
\section*{Supplementary material: R code}
\addcontentsline{toc}{section}{Supplementary material: R code}

The following script reproduces all results.
It requires only base R.

{\small
\begin{Verbatim}
# Supplementary code: toy example for
# "Population-adjusted indirect comparisons depend on unverifiable assumptions
#  about the joint covariate distribution of the aggregate-data trial"

set.seed(2027)

# Data-generating mechanism ------------------------------------------------
c0 <- -0.7
f <- function(x1, x2, trt) x1 + x2 + trt * (c0 + x1^2 * x2)
tau_true <- function(x1, x2) c0 + x1^2 * x2

# AB trial (IPD) -----------------------------------------------------------
n_AB <- 1000
ipd_AB <- data.frame(
  x1  = rnorm(n_AB),
  x2  = rnorm(n_AB),
  trt = rbinom(n_AB, 1, 1/2)
)
ipd_AB$y <- f(ipd_AB$x1, ipd_AB$x2, ipd_AB$trt) + rnorm(n_AB)

# Correctly specified outcome model
fit_AB <- lm(y ~ x1 + x2 + trt + trt:I(x1^2 * x2), data = ipd_AB)

tau_hat <- function(fit, newdata) {
  predict(fit, transform(newdata, trt = 1)) -
    predict(fit, transform(newdata, trt = 0))
}

# True AC population --------------------------------------------------

n_AC <- 1e5

ipd_AC <- data.frame(
  x1 = rnorm(n_AC)
)

ipd_AC$x2 <- (ipd_AC$x1^2 - 1) / 2 +
  rnorm(n_AC) / sqrt(2)

# Published aggregate summaries of the AC trial
agg_AC <- c(
  mean_x1 = mean(ipd_AC$x1), sd_x1 = sd(ipd_AC$x1),
  mean_x2 = mean(ipd_AC$x2), sd_x2 = sd(ipd_AC$x2)
)

# Reconstruction 1: bivariate normal ----------------------------------------
rho_AB <- cor(ipd_AB$x1, ipd_AB$x2)
z1 <- rnorm(n_AC)
z2 <- rho_AB * z1 + sqrt(1 - rho_AB^2) * rnorm(n_AC)
pseudo_AC_normal <- data.frame(
  x1 = agg_AC["mean_x1"] + agg_AC["sd_x1"] * z1,
  x2 = agg_AC["mean_x2"] + agg_AC["sd_x2"] * z2
)

# Reconstruction 2: exact marginals, correct correlation --------------

pseudo_AC_exact <- data.frame(
  x1 = rnorm(n_AC),
  x2 = (rchisq(n_AC, df = 1) - 1) / 2 +
    rnorm(n_AC) / sqrt(2)
)

# Reconstruction 3: MAIC (entropy-balancing) weights on the AB IPD -----------
maic_weights <- function(G, target) {
  Gc <- sweep(G, 2, target)
  Gc <- sweep(Gc, 2, apply(Gc, 2, sd), "/")
  obj <- function(a) { z <- drop(Gc %*% a); m <- max(z); m + log(sum(exp(z - m))) }
  grd <- function(a) { z <- drop(Gc %*% a); e <- exp(z - max(z)); colSums(Gc * e) / sum(e) }
  a <- optim(rep(0, ncol(Gc)), obj, grd, method = "BFGS",
             control = list(reltol = 1e-12, maxit = 1000))$par
  z <- drop(Gc %*% a); w <- exp(z - max(z))
  w / sum(w)
}

G_AB <- with(ipd_AB, cbind(x1 = x1, x2 = x2, x1sq = x1^2, x2sq = x2^2))
target_AC <- with(as.list(agg_AC), c(
  x1 = mean_x1, x2 = mean_x2,
  x1sq = sd_x1^2 + mean_x1^2, x2sq = sd_x2^2 + mean_x2^2
))
w_AB <- maic_weights(G_AB, target_AC)
ess_AB <- 1 / sum(w_AB^2)

# Summaries of the populations ----------------------------------------------
summ  <- function(d) c(colMeans(d), apply(d, 2, sd), cor = cor(d$x1, d$x2))
wsumm <- function(d, w) {
  cw <- cov.wt(d, wt = w, cor = TRUE)
  c(cw$center, sqrt(diag(cw$cov)), cor = cw$cor[1, 2])
}
summ_tab <- rbind(
  true_AC          = summ(ipd_AC),
  pseudo_AC_normal = summ(pseudo_AC_normal),
  pseudo_AC_exact  = summ(pseudo_AC_exact),
  MAIC_weighted_AB = wsumm(ipd_AB[, c("x1", "x2")], w_AB)
)
colnames(summ_tab) <- c("mean_x1", "mean_x2", "sd_x1", "sd_x2", "cor")

# Transported B vs A effect in the AC population ------------------------------
w_B <- w_AB * (ipd_AB$trt == 1)
w_A <- w_AB * (ipd_AB$trt == 0)

res <- c(
  truth                = mean(tau_true(ipd_AC$x1, ipd_AC$x2)),
  STC_true_AC_IPD      = mean(tau_hat(fit_AB, ipd_AC)),
  STC_bivariate_normal = mean(tau_hat(fit_AB, pseudo_AC_normal)),
  STC_exact_marginals  = mean(tau_hat(fit_AB, pseudo_AC_exact)),
  MAIC_outcomes        = sum(w_B * ipd_AB$y) / sum(w_B) -
                         sum(w_A * ipd_AB$y) / sum(w_A)
)

# Figure: similar summaries, very different joint distributions --------------
plot_populations <- function() {
  op <- par(mfrow = c(2, 2), mar = c(4, 4, 2.5, 1))
  on.exit(par(op))
  lim <- list(xlim = c(-4, 4), ylim = c(-4, 8))
  plot(ipd_AC[1:2000, ], pch = 16, cex = 0.4, col = "darkgreen",
       main = "True AC population", xlim = lim$xlim, ylim = lim$ylim)
  plot(pseudo_AC_normal[1:2000, ], pch = 16, cex = 0.4, col = "grey40",
       main = "(1) Bivariate normal", xlim = lim$xlim, ylim = lim$ylim)
  plot(pseudo_AC_exact[1:2000, ], pch = 16, cex = 0.4, col = "steelblue",
       main = "(2) Exact marginals, cor = 0", xlim = lim$xlim, ylim = lim$ylim)
  plot(ipd_AB$x1, ipd_AB$x2, pch = 16, col = adjustcolor("darkorange", 0.6),
       cex = 0.4 * sqrt(w_AB * n_AB), xlab = "x1", ylab = "x2",
       main = "(3) MAIC-weighted AB", xlim = lim$xlim, ylim = lim$ylim)
}

if (sys.nframe() == 0) {   # when run as a standalone script
  print(summary(fit_AB))
  print(round(summ_tab, 3))
  print(c(ESS = ess_AB, n_AB = n_AB))
  print(round(res, 3))
  plot_populations()
}

\end{Verbatim}
}

\end{document}

%% file: numbers.tex
\newcommand{\nAB}{1000}

\newcommand{\resTruth}{0.31}
\newcommand{\resTrueIPD}{0.34}
\newcommand{\resNormal}{-0.67}
\newcommand{\resExact}{-0.68}

\newcommand{\resMAICout}{-0.75}
\newcommand{\SummaryRows}{%
True $AC$ population & $-0.00$ & $0.00$ & $1.00$ & $1.00$ & $-0.00$ \\
(1) Bivariate normal & $-0.00$ & $0.00$ & $1.00$ & $1.00$ & $-0.03$ \\
(2) Exact marginals & $0.00$ & $-0.00$ & $0.99$ & $1.00$ & $0.00$ \\
(3) MAIC-weighted $AB$ & $-0.00$ & $0.00$ & $1.00$ & $1.00$ & $-0.02$ \\
}